\documentclass[a4paper,UKenglish,numberwithinsect]{lipics-v2021}

\newcommand{\Cstar}{C}
\newcommand{\cmain}{\frac{9\sqrt{6}}{2}}
\newcommand{\EE}{\mathbb E}
\newcommand{\QQ}{\mathbb Q}

\newcommand{\floor}[1]{\left\lfloor#1\right\rfloor}
\newcommand{\ceil}[1]{\left\lceil#1\right\rceil}
\newcommand{\norm}[1]{\left\lVert#1\right\rVert}
\newcommand{\poly}{\operatorname{poly}}
\newcommand{\calD}{\mathcal D}
\newcommand{\calS}{\mathcal S}
\newcommand{\eps}{\varepsilon}

\newcommand{\role}[1]{\textit{#1.}\enspace}

\usepackage{booktabs}
\AtBeginDocument{\DeclareFontFamily{U}{msb}{}\DeclareFontShape{U}{msb}{m}{n}{<-> msbm10}{}}

\hideLIPIcs
\title{Counting Lattice Rectangles in~\texorpdfstring{\scalebox{1.44}{\large\mathversion{normal}$n^{o(1)}$}}{n\string^(o(1))}~Bit~Operations}
\newcommand{\runningtitle}{Counting Lattice Rectangles in Subpolynomial Time}
\titlerunning{\runningtitle}
\author{Dmitry Babichev}{Independent researcher, France}{}{}{}
\author{Tatiana Shpakova}{Independent researcher, France}{}{}{}
\authorrunning{D. Babichev and T. Shpakova}
\Copyright{Dmitry Babichev and Tatiana Shpakova}
\AtBeginDocument{\hypersetup{pdfsubject={Exact counting on a square lattice}}}
\makeatletter
\let\@oddfoot\@empty
\makeatother

\begin{document}
\raggedbottom
\nolinenumbers
\maketitle
\smallskip
{\noindent\small{\sffamily\bfseries\color{lipicsGray}GitHub}\enspace
\href{https://github.com/flykiller/lattice-rectangles-one-value-subpoly}%
{\textcolor[RGB]{20,75,124}{\texttt{https://github.com/flykiller/lattice-rectangles-one-value-subpoly}}}\par}
\pdfbookmark[1]{Abstract}{abstract}
\begin{abstract}
Let $F(n)$ count the rectangles with vertices on an $n\times n$ grid
of points. Each set of four vertices counts once, including squares
and tilted rectangles. Given $n$ in binary, our deterministic
algorithm computes the single value $F(n)$ exactly in at most
\[
  2^{\left(9\sqrt{6}/2+o(1)\right)\log_2 n\,/\,\sqrt{\log_2\log_2 n}}
  \quad\text{bit operations}.
\]
This bound includes preprocessing and output. It is subexponential
in the input length and also bounds the working space in bits.

We encode two adjacent sides by four integers and count translations
locally. Interleaving the digits of the four integers lets us test
perpendicularity modulo many integers using only \mbox{$(8+o(1))\log_2 n$}
bits across all tests. The resulting tensor network has a complete
graph. We arrange its vertices in a grid and factor each crossing
in two ways. This lets us choose independently for each summand
whether to contract rows or columns, controlling the sum of squared
index lengths. A tensor conversion theorem then replaces the reduced
complete graph by a Boolean cube.

The cost of evaluating the cube depends on the largest matrix
dimension. We show that a suitable choice of nine coordinates to
contract last gives the same leading bound as in the uniform case
where every edge length equals the root mean square of the original
lengths. The algorithm finds and verifies the identities it uses for
tensor conversion and matrix multiplication.
\end{abstract}

\section{Introduction}\label{sec:intro}

A $3\times3$ grid of points contains ten rectangles. Choosing two rows
and two columns gives nine. Joining the midpoints of the four sides
gives the tenth.

Let $F(n)$ count unordered sets of four distinct points of
$\{0,\ldots,n-1\}^2$ forming a rectangle. We include squares
and every orientation. The first eight terms of the sequence~\cite{oeis}
are $0$, $1$, $10$, $44$, $130$, $313$, $640$ and $1192$.
There are $\binom n2^2$ axis-parallel rectangles. Including tilted
rectangles brings the total to $F(n)=\Theta(n^4\log n)$~\cite{r1}.

Given $n\ge1$ in binary, we want just $F(n)$. Writing the full table
$F(1),\ldots,F(n)$ takes $\Theta(n\log n)$ bits. A single answer takes
only $\Theta(\log n)$ bits. Can we compute it in time subexponential in
the input length? All logarithms are to base two.

\begin{theorem}\label{res:main}
A deterministic algorithm computes $F(n)$ exactly. Its running time
in bit operations, including all preprocessing and output, satisfies
\begin{equation}\label{eq:time}
  T(n)\le 2^{(\Cstar+o(1))\,\log n/\sqrt{\log\log n}}
       = n^{(\Cstar+o(1))/\sqrt{\log\log n}},
  \qquad \Cstar=\cmain .
\end{equation}
The same bound holds for the number of bits of working space.
\end{theorem}

Thus $T(n)=o(n^\eps)$ for every fixed $\eps>0$. For a $b$-bit input,
this gives $2^{O(b/\sqrt{\log b})}$ bit operations even though one side
component alone can take $2^{\Theta(b)}$ values.

\role{Cost model}
We charge for arithmetic, addressing and data movement on a random
access machine with initially empty working memory. All operands and
addresses have polynomial bit length, so~\eqref{eq:time} absorbs
polynomial overhead per operation (Appendix~\ref{ap:cost}).

\subsection{Related work and our contribution}\label{sec:related}

Grouping by primitive direction~\cite{farey} gives weighted floor sums.
For one value, Babichev and Babichev~\cite{mfcs,r1} evaluate them in
$O(n\log^2 n)$ arithmetic operations. Babichev and Shpakova~\cite{r3}
reduce this to $O(n\log n)$. Theorem~\ref{res:main} gives a
subpolynomial bound in bit operations.

For the entire table $F(1),\ldots,F(N)$, Babichev and
Pinchuk~\cite{r2} give an algorithm using $O(\mathcal M(N)\log N)$
ring operations, where $\mathcal M(N)$ is the cost of multiplying two
degree-$N$ polynomials. Their subsequent algorithm~\cite{allvalues}
uses $O(N\log N)$ word operations, or $O(N\log^2 N)$ bit operations
on a logarithmic-cost RAM.

We use tensor network methods~\cite{claude,eth}. Related applications
include counting lattice points in discs with ArithNet~\cite{tulsyan},
computing the prime-counting function modulo two~\cite{tulsyan-parity}
or exactly~\cite{ni}, and finding the least prime in an arithmetic
progression~\cite{tulsyan-ap}.

\role{Our contribution}
We count translations locally and send only $(8+o(1))\log n$ bits
to all perpendicularity tests combined. Even small tests can produce
an exponentially large table when combined. We adapt the crossing
construction of~\cite[Appendix~B]{claude} to unequal index lengths
and choose between grouping rows and columns for each summand.
This controls the sum of squared index lengths.

After conversion to a Boolean cube~\cite{euclid}, we turn this
average bound into a bound on \emph{every} matrix product.
The logarithm of the largest matrix side is at most
$(2\sqrt6+o(1))\log n/\sqrt{\log\log n}$. The square multiplication
bound~\cite{square,uz} gives $\Cstar=(9/4)\cdot 2\sqrt6=9\sqrt6/2$.

\role{Uniformity and verification}
The algorithm checks all identities it finds and uses an exact
arithmetic fallback if the search fails. Its correctness is
independent of three inputs to the time analysis, namely the
Hardy--Ramanujan partition estimate~\cite{hr}, fixed-motif
conversion~\cite{euclid} and the rational matrix rank bound~\cite{square,uz}.
Appendix~\ref{ap:checks} explains this distinction in the Lean formalisation.

\subsection{From a rectangle to a graph of tables}\label{sec:idea}

On a grid of $1000\times1000$ points, draw two sides from a common corner.
One goes $240$ units right and $160$ up. The other goes $c$ units left
and $450$ up. How many rectangles do the four choices
$c=175,268,300,400$ give altogether?

\role{One shared index}
Number the choices $s=0,1,2,3$ in the given order.
Let $L(s)$ count placements. Set $R(s)=1$ if the dot product
$160\cdot450-240c$ is zero and $R(s)=0$ otherwise.
Only $s=2$, with $c=300$, gives a right angle. The spans are
$240+300=540$ and $160+450=610$. There are $1000-540=460$
horizontal positions and $1000-610=390$ vertical ones.
Thus $L(2)=460\cdot390=179\,400$, and the four choices contribute
\[
  \sum_{s=0}^3 L(s)R(s)
  =228\,150\cdot0+191\,880\cdot0+179\,400\cdot1+140\,400\cdot0
  =179\,400 .
\]
Summing the tables independently would give $739\,830$, counting all four shapes.

\begin{figure}[!htb]
\centering
\includegraphics{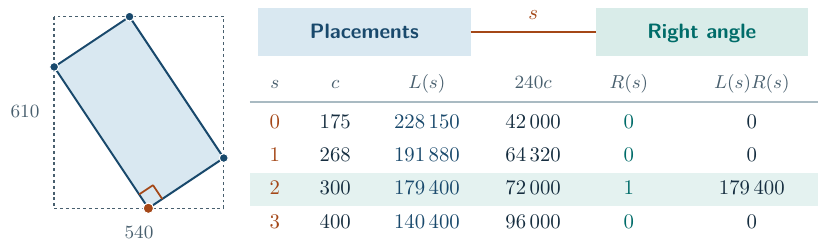}
\caption{At $s=2$ both sides start at the marked corner.
The edge on the right selects the same row of both tables.
Only the highlighted row contributes.}
\label{fig:rectangle}
\end{figure}

\role{What the graph records}
In Figure~\ref{fig:rectangle} each table is a \emph{vertex}
of the computational graph. An \emph{edge} joins two tables sharing
an index. Its length is the number of bits in that index, here two.

With several edges, choose an index for each edge, multiply the selected
table entries and sum over all choices. This gives the value of the
\emph{tensor network}~\cite{mao,forney}. To \emph{contract} two tables, sum over
their common indices. For instance, contracting $L(s)$ with $B(s,t)$
gives a table $\sum_s L(s)B(s,t)$ indexed by $t$.

\role{Why use several tests}
In general the sides from the leftmost lowest corner are
$(a,b)$ and $(-c,d)$, with $a,d>0$ and $b,c\ge0$. We can test $ac=bd$
one modulus at a time. In our example the target is $bd=72\,000$.
Modulo $512$, even $c=268$ passes since $72\,000-64\,320=15\cdot512$.
Modulo $625$, even $c=175$ passes since $72\,000-42\,000=48\cdot625$.
Only $c=300$ passes both. Indeed, the spans are at most $999$, so
$ac,bd\le\lfloor999^2/4\rfloor=249\,500$. Passing both tests makes
$ac-bd$ a multiple of $512\cdot625=320\,000$. It must therefore vanish.

\role{How the graph grows}
Using a full side component as one index would already require order
$n$ entries. We therefore distribute
the digits of all four components among rows. Each row counts possible
placements and sends a short summary to each of several tables testing
$ac=bd$ modulo different integers. Each row and each test is a vertex. The packet sent from a row to
a test is their common index. When we group each row with two tests,
every pair of groups shares packets. The graph is now complete, as
illustrated in Figure~\ref{fig:algorithm}.

This leaves a different obstacle. Joining two large groups requires a
table with one entry for every assignment on the edges still leaving
them. The order of contraction matters~\cite{markov,ogorman}.
Our algorithm changes the graph before these tables become large.
Section~\ref{sec:roadmap} describes the successive changes and how their
costs fit together.

\section{Overview of the algorithm}\label{sec:roadmap}

A table indexed by $b$ bits has $2^b$ entries. To save a factor in
the exponent, we must control the number of bits present \emph{at the
same time}. We first bound the total number of bits in the network,
then their distribution among edges, and finally the largest index
of a matrix product. These three measures serve different purposes.

Write $\ell(u)=1+\floor{\log u}$ for the bit length of a positive
integer. Put $B=\ell(2n)$, $t=\ell(B)$ and $U=B/\sqrt t$. Thus $B$
exceeds the input length by one and $U\sim\log n/\sqrt{\log\log n}$.
The target is $2^{o(U)}$ operations before the matrix products.

\role{Choosing a dimension}
The last graph will be a cube with $m$ coordinates and $K=2^m$
vertices. A larger cube spreads the bits among more vertices, but
specifying its conversion and multiplication identities also takes
more work. Before constructing the network, the algorithm tests finite
integer identities for every $m\ge1$ with $2^m\le t$. It takes the
largest $m$ for which both kinds are available. The search costs
$2^{o(U)}$ and the selected dimension tends to infinity.
Appendices~\ref{sec:search} and~\ref{ap:rank} give the two tests. If no dimension qualifies or the reduction
would have depth zero, the exact formula in Appendix~\ref{ap:small}
applies.

\begin{table}[!htb]
\caption{Stages after choosing $m$. The last column bounds the logarithm
of the total work over all calls to each stage.}
\label{tab:stages}
\small
\setlength{\tabcolsep}{3pt}
\begin{tabular*}{\linewidth}{@{\extracolsep{\fill}}cllr@{}}
\toprule
Section & Stage & Result & $\log$ work\\
\midrule
\ref{sec:encoding} & Encode digits & Complete graphs of row tables & $o(U)$\\
\ref{sec:grids} & Group rows or columns & Complete graphs on $K$ vertices & $o(U)$\\
\ref{sec:conversion} & Change the graph & Cubes on the same vertices & $o(U)$\\
\ref{sec:merging} & Order the axes & A list of pairs to contract & $o(U)$\\
\ref{sec:merging}--\ref{sec:endings} & Contract the pairs & One number per cube & $(C+o(1))U$\\
\ref{sec:assembly} & Combine the results & The integer $F(n)$ & $o(U)$\\
\bottomrule
\end{tabular*}
\end{table}

\role{Why squares of lengths appear}
A new edge concatenates many old indices. Its length is a sum, so
a single long index can dominate a later product. Squaring the sum
allows us to use Cauchy--Schwarz. More importantly, the two ways of
grouping a grid obey a \emph{joint} bound on their squared lengths.
We can compare the two costs before writing either set of tables
and pay only the smaller normalised cost.

\role{Where the coefficient enters}
At the start the total number of bits is about $8B$. Grouping and
conversion give a bound on the mean square length of a cube edge.
To pass from this average to the largest matrix, we choose which
coordinates to leave until last. This bounds the logarithm of the
largest square side by $(2\sqrt6+o(1))U$. Using the exponent bound $9/4$
for square multiplication turns $2\sqrt6$ into $9\sqrt6/2$.
Table~\ref{tab:stages} locates this cost in the computation.

\section{Encoding a rectangle}\label{sec:encoding}

A direct test of the dot product reads all four components of the
sides. To distribute the work, we replace this single test by several
smaller ones. The choice of digit positions matters. It allows each
row to send a short integer to a test even when the digits it holds
are far apart in the original word.

\subsection{Side components and placements}\label{sec:placement}

Use the vectors from Section~\ref{sec:idea}. If $x,y$ are the minimum
horizontal and vertical coordinates, the chosen corner is $(x+c,y)$.
The four corners fit and form a rectangle precisely when
\begin{equation}\label{eq:rectangle}
 ac=bd,\qquad x+a+c\le n-1,\qquad y+b+d\le n-1,\qquad x,y\ge0 ,
\end{equation}
where $a,d>0$ and $b,c\ge0$. This describes each rectangle exactly
once, including horizontal rectangles and squares
(Appendix~\ref{ap:digits}). We keep the four side components as
words. The two translation variables will contribute multiplicities
to the tables.

\begin{definition}\label{def:network}
A network has a finite undirected graph. Edge $e$ carries a binary
string $s_e$ of length $b_e\ge0$, and vertex $v$ carries a function
$A_v$ of the strings incident to it. Its value is
\begin{equation}\label{eq:network}
 Z(A,b)=\sum_{(s_e)_e}\ \prod_{v} A_v((s_e)_{e\ni v}).
\end{equation}
A zero length allows only the empty string. Parallel strings can be
concatenated. A contraction multiplies the functions of a vertex set
and sums out all its internal strings.
\end{definition}

Contraction preserves~\eqref{eq:network} by rearranging finite sums.
The functions initially count choices or test conditions. Later they
can have signed entries. We use $[P]$ for the indicator of $P$.

\subsection{Why the digits are interleaved}\label{sec:rows}

\begin{figure}[!htb]
\centering
\includegraphics{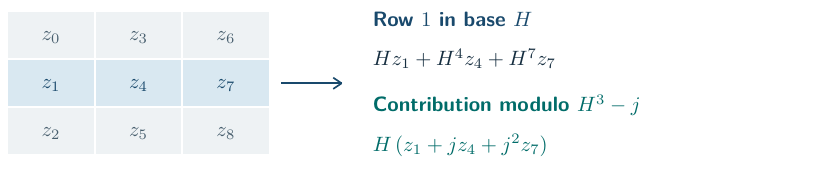}
\caption{Digits in one row contribute a polynomial evaluated at $j$.
The test knows the row number, so it restores the common factor $H$.}
\label{fig:digits}
\end{figure}

Write each word $z$ in $r^2$ digits in base $H$, starting with the
least significant digit. Row $u$ receives positions
$u,r+u,2r+u,\ldots$, for $0\le u<r$. To test modulo $P_j=H^r-j$ we can replace every
factor $H^r$ by the small integer $j$. For $r=3$ the three positions
$1,4,7$ therefore have a common factor $H$ and the remaining weights
are just $1,j,j^2$ (Figure~\ref{fig:digits}).

In general row $u$ sends test $j$ the four values, one for each word,
\begin{equation}\label{eq:rows}
 U_{u,j}(z)=\sum_{i=0}^{r-1}z_{ir+u}j^i,\qquad
 z\equiv\sum_{u=0}^{r-1}H^u U_{u,j}(z)\pmod {P_j}.
\end{equation}
We call these four integers a packet. The test reconstructs the
residues by~\eqref{eq:rows} and returns $[ac\equiv bd\bmod P_j]$.

\role{Why $2r+1$ tests suffice}
The difference $ac-bd$ may have twice as many bits as one word.
Each modulus accounts for roughly a $1/r$ fraction of one word.
The moduli can share factors. One extra test covers the resulting
loss in the number of independent bits. Lemma~\ref{lem:consecutive} gives the exact divisibility
argument. The choice of $r$ and $H$ in~\eqref{eq:depth}--\eqref{eq:words} ensures
that all the tests pass exactly when $ac=bd$.

\subsection{Counting placements locally}\label{sec:local}

The first inequality of~\eqref{eq:rectangle} asks whether subtracting
$a+c+x$ from $n-1$ leaves a nonnegative result. Consecutive digits
need to share only the borrow. We fix the two borrow sequences for
the two subtractions. Two further flags record whether a nonzero digit
has occurred in $a$ and in $d$. These choices use six bits at each
interior digit boundary.

Given the boundary states, a row can count eligible translation digits
independently at each position. For every choice of its side digits,
it multiplies these counts and adds the result to the entry indexed
by the outgoing packets. Summing over the states counts a placement
once, since its digits determine a unique sequence of states.
Appendix~\ref{ap:digits} specifies the endpoints and the exact local
count in~\eqref{eq:carry}.

\subsection{How the complete graph arises}\label{sec:initial}

We now have $r$ row tables and $2r+1$ test tables. Every row sends a
packet to every test. Fix the packets at the last test and retain its
value as a scalar multiplier. The other $2r$ tests can be distributed
evenly. Form group $G_u$ from row $u$ and tests $2u+1,2u+2$ by
summing over the two packets internal to the group.

\begin{figure}[!htb]
\centering
\includegraphics{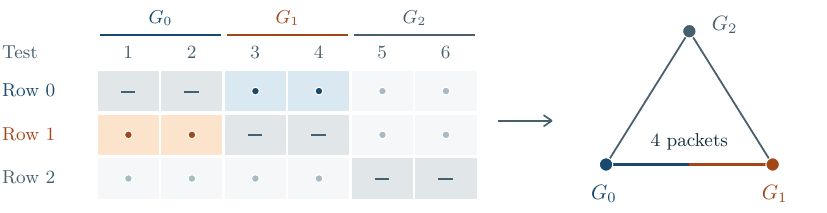}
\caption{Three rows after fixing test $7$. Dashes mark internal
packets. The two blue and two orange cells together form the index
shared by $G_0$ and $G_1$. Every other pair has the same pattern.}
\label{fig:algorithm}
\end{figure}

For any two groups, each sends two packets to the other, as in
Figure~\ref{fig:algorithm}. Each integer of a packet fits in $w$ bits,
so each edge of this complete graph has length $16w$. Summing the
graph values with their last-test multipliers over all fixed packets
and boundary states gives $F(n)$.

For the choice $r=K^{d_0}$ in~\eqref{eq:depth}, the depth
$d_0$ is asymptotic to $t/(3m)$ and $r^2w\sim B$. Each of the $r$ rows sends $2r+1$ packets of $4w$ bits, so the total
number of bits and the number incident to a single group are,
respectively,
\[
  4r(2r+1)w=(8+o(1))B,
  \qquad 16(r-1)w=O(B/r)=o(U).
\]
Thus every initial table can be written in $2^{o(U)}$ bit operations.
The choices of boundary states and last-test packets also cost only
$6(r^2-1)+4rw=o(U)$ bits to specify. Appendix~\ref{ap:digitcost}
bounds the work over all choices.

\section{Reducing complete graphs}\label{sec:grids}

Putting the vertices in a grid suggests two ways to reduce their
number. We could contract each row, or we could contract each column.
An edge within a row disappears in the first choice, and an edge
within a column disappears in the second. An edge running diagonally
survives \emph{both} choices. The purpose of this section is to avoid
paying its full cost twice.

\subsection{Two ways to separate the same four ends}\label{sec:twocuts}

Take two rows and two columns. The opposite corners share two strings.
Give the four ends independent names $x,y,u,v$, in row order. The
condition on them is $[x=v][y=u]$. Throughout this construction the letters
$x,y,u,v$ denote strings. The two diagonal lengths may differ.

\begin{figure}[!htb]
\centering
\includegraphics{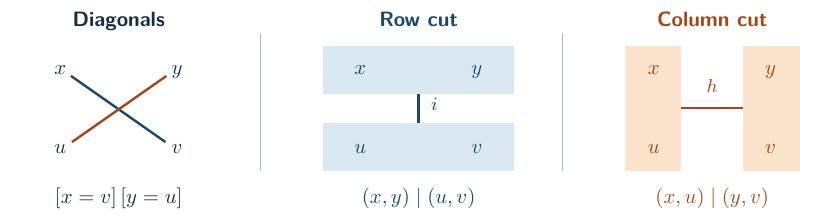}
\caption{A pair of diagonals and the two cuts. In a fixed summand,
the row factors share index $i$ and the column factors share index $h$.
Either pair of factors gives the same array after summing its index.}
\label{fig:grid}
\end{figure}

The crossing identity of~\cite[Appendix~B]{claude} writes a scaled
copy of the equality condition as a short sum of arrays $A_s$.
Each $A_s$ has \emph{both} factorisations in Figure~\ref{fig:grid}
and~\eqref{eq:cross}.
For the row cut the first factor reads $(x,y)$ and the second reads
$(u,v)$. They communicate through one index $i$. The column cut uses
$(x,u)$ and $(y,v)$ with another index $h$.

The choice is made \emph{after} fixing $s$. This is crucial. If only the two sums agreed, we would have to choose one cut
for the whole sum. Agreement term by term lets one summand use rows
and the next use columns. Lemma~\ref{lem:cross} gives the
integer factors and a joint bound on the two index lengths, also
for unequal diagonals. The construction extracts one coefficient of
a polynomial in two ways. Expansion at zero gives one cut and
expansion at infinity gives the other.

\subsection{Choosing a direction for the whole grid}\label{sec:split}

Suppose there are $N=K^j$ vertices with $j>1$. Take
$a=\floor{j/2}$ and $b=j-a$ and put the vertices in their current
order in $R=K^a$ rows and $S=K^b$ columns. Every diagonal belongs
to a unique two-by-two subarray. Apply the crossing identity once to
the two diagonals of each subarray, skipping boxes with two empty
strings. Expand the outer sums, so each term specifies one coefficient
$s$ per subarray.

For the row choice, two rows keep their $S$ direct strings in common
columns and acquire one index $i$ from each pair of columns.
Concatenating these strings gives their new edge. Multiply the factors
in each row and sum out its internal strings to get one table.
The column choice interchanges rows and columns. The equality for
each $A_s$ ensures that these two smaller graphs have the same value.

\role{Comparing lengths}
We need only the lengths to decide which tables to construct. For a
graph with $N=K^j$ vertices define
\begin{equation}\label{eq:size}
 E=\sum_e b_e^2,\qquad A^2=N^2E/2 .
\end{equation}
By Cauchy--Schwarz, $A$ bounds the total number of edge bits. The
exponent $j$ measures how far we are from the target $K$. With
$A_R,A_S$ computed from the proposed lengths, take rows if
$A_R^2/a\le A_S^2/b$ and columns otherwise. Form only the chosen
tables. Repeat until $j=1$, add the results and divide by the
prescribed integer scales.

\role{Why one of the two cuts saves enough}
Consider a fixed pair of rows. The new edge joins $S$ direct strings
and $\binom S2$ crossing indices of lengths $p$. Each crossing
represents two old edges, so give it weight two in Cauchy--Schwarz.
Since $S+2\binom S2=S^2$, the new squared length is at most
\[
  S^2\left(\sum_{\rm direct} b_e^2+
                \tfrac12\sum_{\rm crossings}p^2\right).
\]
The column calculation gives the same estimate with $R$ and the
other lengths $q$. Multiplying by $R^2/2$ for rows and $S^2/2$ for
columns gives both estimates the common factor $N^2/2$. Each direct
edge is counted once. Each crossing contributes $(p^2+q^2)/2$, which
Lemma~\ref{lem:cross} bounds by the sum of the two old squared lengths
up to lower order terms. Thus
\[
 \min\left\{\frac{A_R^2}{a},\frac{A_S^2}{b}\right\}
 \le \frac{A_R^2+A_S^2}{a+b}
 \le \big(1+O(1/t)\big)\frac{A^2}{j}+O(N^4t^4)
\]
by Lemma~\ref{lem:step}. This explains the normalisation by $j$.

\role{Size at the end}
Initially $A$ is about $8B$ and
$j$ is about $t/(3m)$. At the end $j=1$. Thus the reduction saves a
factor of order $t/m$ in the squared size. Proposition~\ref{prop:input}
makes the accumulated errors uniform and gives
\begin{equation}\label{eq:budget}
 \frac{K^2 E}{4U^2}\le (96+o(1))m .
\end{equation}
The number of resulting graphs and the total work to construct them
are both $2^{o(U)}$.

\section{From all pairs to coordinate edges}\label{sec:conversion}

Even after the reduction, every pair of vertices shares an index.
Merging two large groups could bring many of these indices into a
single product. We want a graph in which we can merge whole families
of pairs and predict exactly which indices survive. A Boolean cube
has this property. Erasing a coordinate pairs the vertices and leaves
a cube of one lower dimension.

\begin{figure}[!htb]
\centering
\includegraphics{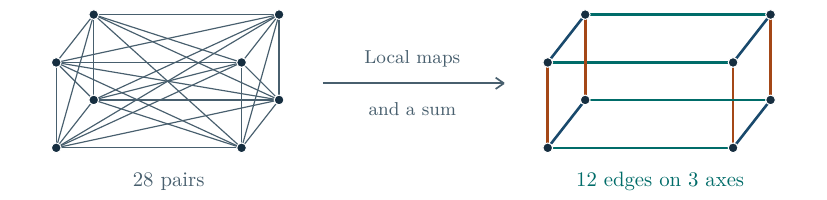}
\caption{The same eight vertices with two different sets of edges.
The three colours on the right indicate which bit changes. Each term
of the conversion uses a local linear map at each vertex.}
\label{fig:cube}
\end{figure}

Label the $K=2^m$ vertices by bit strings in $V=\{0,1\}^m$. Write
$\calD$ for all unordered pairs and $\calS$ for the pairs differing
in exactly one bit. Each vertex of the cube has just $m$ neighbours
(Figure~\ref{fig:cube}).

\subsection{How to preserve all the equalities}\label{sec:maps}

An edge implements a simple condition. If its two ends are allowed
independent strings, the entry is one when the strings agree and zero
otherwise. The product of these conditions is the \emph{graph tensor}
of the network~\cite{cvz,zhou}. Multiplying by the vertex tables and
summing all ends recovers~\eqref{eq:network}.

A single bit can travel between opposite corners of a square by
requiring equality along a path of two edges. The intermediate
vertex simply copies it, since
\[
  \sum_{z\in\{0,1\}}[x=z][z=y]=[x=y].
\]
Sending many strings this way can load the same edge repeatedly. The conversion theorem of~\cite{euclid} instead
expresses the old equality conditions as a sum of cube tensors with
linear maps at the vertices. Each map converts only the indices at
its own vertex. We can therefore apply it directly to the vertex
table and evaluate the resulting cube.

The reason a cube works can be seen on one face. For four points
in the plane, the sum of the squared diagonals is at most the sum
of the squared sides. The same comparison holds in the spaces
required by the conversion theorem. It bounds the sum over all
pairs by a multiple of the sum over edges. Lemma~\ref{lem:metric} proves the required
inequality for every dimension. Proposition~\ref{prop:EP} translates
it into the corresponding conversion bound.

\subsection{Using finite identities}\label{sec:use}

The theorem applies to each fixed cube, whereas our dimension grows.
The algorithm needs a way to reuse a short list of identities as
the strings get longer. It records the proportions of the edge
lengths, rounding each upwards to a multiple of $1/K^2$ of the longest
length. This gives a finite catalogue of patterns for a given $K$.

\role{Why a bounded search suffices}
For each pattern the algorithm tries integer codes up to $t$ and
checks the proposed identity entry by entry. At fixed $m$ the
conversion theorem guarantees a finite code for every pattern.
The maximum of these finitely many codes is eventually below $t$.
The same reasoning applies to the square multiplication identity.
Thus every fixed dimension eventually qualifies, even without an
explicit bound on the size of its codes. The search costs
$2^{\poly(t)}=2^{o(U)}$ bit operations (Appendix~\ref{sec:search}).

\role{Reusing a pattern}
With $K=4$ and longest length
$31$, an edge of length $9$ receives
$\ceil{16\cdot9/31}=5$ positions in the basic pattern. If an identity
covers one such pattern, two copies suffice. The longest edge is padded
from $31$ to $32$ bits, and the shorter edge from $9$ to $10$.
Both ends of every added bit are fixed at zero. This preserves the
original sum.

For each copy choose one term of its verified identity. Concatenate
the new fields on each cube edge, apply the local maps as
in~\eqref{eq:tablemap}, evaluate the cube and sum over all term
choices. Remove the integer scales by exact division. If all lengths
vanish, the answer is the product of the vertex entries.

The rounding and the number of copies are controlled in
Appendix~\ref{ap:padding}. The total preparation cost remains
$2^{o(U)}$. If the new edge lengths are $c_e$, the bound
in~\eqref{eq:budget} becomes
\begin{equation}\label{eq:after}
 \frac{K}{2U^2}\sum_{e\in\calS}c_e^2\le (96+o(1))m .
\end{equation}
This bounds an average over the cube. We next identify which individual
lengths determine the work of a contraction.

\section{Contracting the cube}\label{sec:merging}

What does it cost to join two tables? Their common indices are summed
out, just as the common index is summed out in a matrix product.
Grouping the other indices by which table uses them leaves exactly
three lengths to control.

\subsection{One product per pair}\label{sec:product}

\begin{figure}[!htb]
\centering
\includegraphics{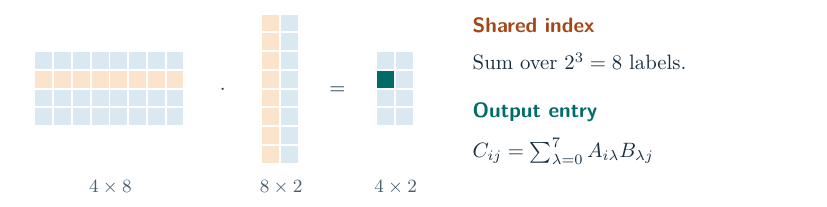}
\caption{A merge with $(a,b,c)=(2,3,1)$. The highlighted row and column
give the marked output entry. Padding to side $8$ preserves all eight
entries of the $4\times2$ output.}
\label{fig:product}
\end{figure}

Let $a$ and $c$ count the external bits of the left and right
tables, respectively. Let $b$ be the number of bits shared by the two. After reordering
the indices the new table is
\begin{equation}\label{eq:product}
 C_{ij}=\sum_{\lambda=0}^{2^b-1} A_{i\lambda}B_{\lambda j},
 \qquad 0\le i<2^a,\quad 0\le j<2^c .
\end{equation}
Pad both inputs with zeroes to squares of side $2^w$, where
$w=\max\{a,b,c\}$, and keep the required part of the output. When
only two tables remain, all indices are shared and a single inner
product gives the answer. Figure~\ref{fig:product} shows one
nonfinal merge.

\subsection{Choosing a sequence of products}\label{sec:sequence}

An axis is one coordinate of the cube. To eliminate it, contract
every pair of vertices differing only there. When the first bit of
a three-dimensional cube is erased, for instance, the vertices
$000$ and $100$ become one table. Its edge to the table for the
pair $010,110$ concatenates the two old edges that changed the second bit.

At every step the current groups consist of all strings agreeing on
the remaining coordinates. Parallel edges concatenate, so their
lengths add. We can therefore try an order of the axes using only
integer lengths. Let $W$ be the largest $w$ before the final inner
product, with $W=0$ when $m=1$. Enumerate the $m!$ orders and select
the first one minimising $W$. This costs $2^{o(U)}$ since $m\le\log t$.
The selected order uses $K-1$ contractions. For instance, on
the cube in Figure~\ref{fig:cube} these are four products, then
two products and finally one inner product. The search compares all
six orders without performing any of these multiplications.

\role{The cost of one square}
A fixed bilinear identity for a small square can be applied recursively
to blocks of larger squares~\cite{strassen}. The algorithm checks the
identity on matrix units. The rank bound over $\QQ$ from~\cite{square,uz}
guarantees a suitable identity for each fixed $m$. As shown in
Appendix~\ref{ap:order}, a product of side $2^w$ requires at most
$2^{(9/4+1/m)w+o(U)}$ bit operations. It remains to control $W$.

\section{An order with small squares}\label{sec:endings}

A few long edges could dominate a matrix dimension even when
the mean square length is small. They are most dangerous near the
end, when many original edges have been combined. We show that
there is an order in which the final coordinates have nearly uniform
bounds. The search in Section~\ref{sec:sequence} does at least as well
as that order.

There are $mK/2$ cube edges. By~\eqref{eq:after}, their root mean
square length is at most $Y/2^{m-1}$, where
$Y=(4\sqrt6+o(1))U$. When $j$ axes remain, each current edge combines
$2^{m-j}$ original edges. If all original lengths were the same,
each current length would thus be at most $2^{1-j}Y$.

In that uniform case the shared index of a merge consists of one
edge, and each external index consists of $j-1$ edges. The largest
index uses at most $(j-1)2^{1-j}Y$ bits. This quantity reaches its
maximum of $Y/2$ at $j=2$ and $j=3$. The next proposition recovers the
same leading bound for nonuniform lengths.

\begin{proposition}\label{prop:order}
Under~\eqref{eq:after}, the minimum peak logarithmic side satisfies
$W\le(2\sqrt6+o(1))U$.
\end{proposition}

\role{Why reserve nine axes}
With ten or more axes still present, Cauchy--Schwarz alone will
suffice. Its bound in units of $Y$ is essentially $j\,2^{(1-j)/2}$,
which drops below $1/2$ at $j=10$ and stays there. We eliminate
directions of large mean square length first, keeping a carefully
chosen set of nine until the end.

For each of the nine remaining directions we must control the
average length even after fixing the other eight bits. A small global
average can hide a large average on one such slice. The key is to
choose many candidate sets whose slices have little overlap.

\role{Finding nine directions simultaneously}
Take $81q$ directions of smallest mean square length, where
$q=\floor{\sqrt m/81}$. Arrange them in nine rows of $9q$ columns
numbered from zero. For each $0\le a,b<q$, the positions
\[
   (u,a+ub),\qquad 0\le u<9,
\]
give a candidate. Two distinct candidates agree in at most one
position, since two points determine an affine function. Hence the
candidates containing any fixed direction use disjoint sets of eight
other bits.

For that direction, choose the slice with the largest absolute
deviation from its mean in each candidate. The centred indicators
of the chosen slices are orthogonal by independence. Measure lengths
in units of $Y/2^{m-1}$. Each selected direction has mean square at
most $m/(m-81q+1)=1+o(1)$. Bessel's inequality therefore bounds the
sum of squared deviations for this direction by a constant.
Summing over the $81q$ directions gives $O(q)$ for $q^2$ candidates.
One candidate therefore has all nine deviations $O(q^{-1/2})$.

Averaging over bits erased later preserves this bound. This proves
that a good order exists. The algorithm itself minimises $W$ over
all orders using only the edge lengths. Appendix~\ref{ap:order}
gives the details.

\section{Combining the bounds}\label{sec:assembly}

There are two possible sources of exponential cost. One is the
number of separate networks to evaluate. The other is the size of
a product within a network. The former contributes only $o(U)$ to the
logarithm of the running time, so the largest matrix determines the
leading coefficient.

\role{Recovering the count}
The placement tables count the choices in~\eqref{eq:rectangle}.
Each crossing and each conversion is an identity after summing its
terms and dividing by its scale. Equation~\eqref{eq:product} evaluates
the remaining sums. Reversing these substitutions and adding the
contributions of the boundary states and last test returns $F(n)$.

\role{The coefficient}
The initial graph has $r$ vertices and all its edges have length
$16w$. Thus $A_0=8r^2w\sqrt{1-1/r}\sim8B$ by~\eqref{eq:size}. The grid reduction starts at $j=d_0\sim t/(3m)$
and ends at $j=1$. Since it controls $A^2/j$ throughout, at the end
we have, by~\eqref{eq:early},
\[
  \frac{K^2E}{4}=\frac{A^2}{2}
    \le (1+o(1))\frac{A_0^2}{2d_0}
    \sim \frac{(8B)^2}{2}\frac{3m}{t}=96mU^2.
\]
Conversion preserves this coefficient in~\eqref{eq:after}.
Dividing the resulting sum of squares by the $mK/2$ cube edges
gives the root mean square bound
\[
  \left(\frac{2}{mK}\sum_{e\in\calS}c_e^2\right)^{1/2}
  \le \frac{(\sqrt{96}+o(1))U}{2^{m-1}} .
\]
By Proposition~\ref{prop:order}, the peak logarithmic side is at
most $(\sqrt{96}/2+o(1))U=(2\sqrt6+o(1))U$. This bound is uniform,
so we can take $W$ to be the maximum over all cubes.

\role{From one product to the full computation}
A path through the grid reduction specifies $O(r^2t\log t)=o(U)$
bits of choices (Appendix~\ref{ap:gridtotal}). The digit encoding
and the conversion each add $o(U)$ bits
(Appendices~\ref{ap:digitcost} and~\ref{ap:padding}).
Consequently there are only $2^{o(U)}$ cubes to evaluate.
Each has $K-1\le t$ contractions. The last inner product uses
at most $2^{2W}$ entries for $m\ge2$, since its two inputs are
outputs of the previous products.

All intermediate integers have bit length polynomial in $B$.
The bit length of a product is bounded by the sum of the input
lengths. A sum of $2^s$ terms needs at most $s$ extra bits beyond
the longest term.
Appendix~\ref{ap:cost} tracks these increases through the table
operations, including the integer scales used for exact division.
Polynomial overhead per arithmetic operation thus contributes only
$o(U)$ to the logarithm of the time. Applying the square multiplication
bound from Appendix~\ref{ap:rank} gives
\begin{equation}\label{eq:combine}
 \log T(n)\le (9/4+1/m)W+o(U)
      \le \left(\frac94\cdot 2\sqrt6+o(1)\right)U .
\end{equation}
As $m$ tends to infinity and $U\sim\log n/\sqrt{\log\log n}$, this
is the time bound in Theorem~\ref{res:main}. Each bit of working
memory incurs a cost when first written, giving the space bound
as well.

\role{Guide to the proofs}
Appendix~\ref{ap:digits} establishes the encoding.
Appendices~\ref{ap:cross}--\ref{ap:grid} justify the two cuts and their
cost. Appendices~\ref{ap:transfer}--\ref{ap:order} treat the finite
identities and the coordinate order. Appendix~\ref{ap:cost} proves
Theorem~\ref{res:main}, using Appendix~\ref{ap:small} for the initial
range.

\phantomsection

\clearpage
\appendix

\section{Correctness and size of the encoding}\label{ap:digits}

The encoding separates placements from the right-angle condition.
We check the correspondence with geometric rectangles, the information
that must cross a digit boundary and the precision required of the
modular tests. Together these justify the complete graph in
Section~\ref{sec:initial}.

\subsection{Uniqueness of the description}\label{ap:geometry}

Given a solution of~\eqref{eq:rectangle}, start at $(x+c,y)$ and
add either, both or neither of $(a,b)$ and $(-c,d)$. The resulting
four points are distinct, since the nonzero sides are perpendicular.
Their minima are $x,y$ and their spans are $a+c,b+d$. Conversely,
at the lowest corner of a tilted rectangle both sides go upwards.
Their horizontal components have opposite signs by perpendicularity.
If a side is horizontal, the leftmost of the two lowest corners fixes
the direction to the right, and the other side points vertically
upwards. In both cases the choice of corner determines $a,b,c,d$
uniquely. This proves the claimed bijection, including for a square.

\subsection{Digit sizes and consecutive moduli}\label{ap:parameters}

We want the total length of a word to be close to $B$ and the
evaluation overhead $rf$ per row to be small compared with a digit.
For the dimension from Section~\ref{sec:roadmap} set $K=2^m$ and
\begin{equation}\label{eq:depth}
 L=\ell(t),\qquad
 d_0=\max\{0,\floor{(t-1-2L)/(3m)}\},\qquad r=K^{d_0}.
\end{equation}
If $d_0=0$ use Appendix~\ref{ap:small}. Otherwise
$r^3t^2\le2^{t-1}\le B$. Since $r^2\ceil{B/r^2}\ge B$, the digits below cover all
possible side and translation components. The remaining parameters are
\begin{equation}\label{eq:words}
\begin{split}
 J&=2r+1,\qquad f=1+\floor{\log J},\qquad
 b_0=\max\{2f+3,\ceil{B/r^2}\},\\
 H&=2^{b_0},\qquad M=rb_0,\qquad w=b_0+rf,\qquad
 P_j=2^M-j\quad(1\le j\le J).
\end{split}
\end{equation}

For one word, replacing $j$ in~\eqref{eq:rows} by $2^f$ gives
\[
  U_{u,j}(z)\le (H-1)\sum_{i=0}^{r-1}2^{fi}<2^{b_0+rf}.
\]
Thus $w$ bits suffice. The congruence in~\eqref{eq:rows} follows
from $H^r\equiv j\bmod P_j$.

\begin{lemma}\label{lem:consecutive}
The $J$ tests together accept precisely when $ac=bd$.
\end{lemma}
\begin{proof}
We use a divisibility bound for consecutive integers, related to
the quotient of their product by their least common multiple
in~\cite{farhi}. If $A,\ldots,A+s$ all divide an integer $D$, their product divides
$s!D$. For $s=0$ this is immediate. Apply induction to the two
intervals of length $s$. Both $(A+s)(s-1)!D$ and $A(s-1)!D$
are multiples of the full product. Subtracting proves the claim.
Now $D=|ac-bd|<2^{2rM}$. Each $P_j\ge2^{M-1}$, and
$M\ge 2rf+2r+1$. Consequently
\[
 \prod_{j=1}^J P_j
 \ \ge\ 2^{(M-1)(2r+1)}
 \ \ge\ 2^{2rM+2rf}
 \ \ge\ (2r)!\,2^{2rM}.
\]
Divisibility at every test forces $D=0$. The converse is immediate.
\end{proof}

\subsection{The state at a digit boundary}\label{ap:states}

Between consecutive digits fix a state of six bits. It consists of two
borrows in $\{0,1,2,3\}$ and two flags recording whether a nonzero digit
has occurred in $a$ and in $d$. Start with zeros and end with zero
borrows and both flags set. Each digit updates its flags by disjunction.
Write $N_i$ for digit $i$ of $n-1$. Given an incoming borrow $v$,
the outgoing one for the first span must satisfy
\begin{equation}\label{eq:carry}
 v'=\ceil{(a_i+c_i+x_i+v-N_i)/H}.
\end{equation}
It lies in the prescribed range. Inductively the borrow after $i$
digits is the ceiling of the difference of the four low parts,
with the signs in~\eqref{eq:carry}, divided by $H^i$.
Indeed, let $D_i$ be the sum of the low $i$ digits of $a,c,x$
minus the low $i$ digits of $n-1$, with place values included.
Then $D_0=0$ and
\[
  D_{i+1}=D_i+H^i(a_i+c_i+x_i-N_i).
\]
Substitute $v=\ceil{D_i/H^i}$ in~\eqref{eq:carry} and use
$\ceil{(s+\ceil z)/H}=\ceil{(s+z)/H}$ for integral $s$. This gives
$v'=\ceil{D_{i+1}/H^{i+1}}$. The final difference
is greater than $-H^{r^2}$. Its ceiling after division is therefore
zero exactly when the first inequality on the spans holds.

For fixed borrows the possible $x_i$ are the integers in
\[
 [0,H)\ \cap\
 \big((v'-1)H-a_i-c_i-v+N_i,\ v'H-a_i-c_i-v+N_i\big].
\]
Count them by the endpoints. Use $b_i,d_i,y_i$ for the second span.
Multiply all these counts over the digits of the row and include
the flag tests. Given the states, all translation digits can be chosen
independently. Conversely, every placement determines all states.
Summing over the $2^{6(r^2-1)}$ interior states counts each placement
once.

\subsection{Total length and construction work}\label{ap:digitcost}

For fixed states, enumerate at most $2^{4rb_0}$ choices of side digits
per row. Each choice gives unique packets and contributes the product
of its translation counts to the corresponding entry. Fix the $4rw$
bits at test $J$. In group $G_u$ the two internal packets use $8w$
bits, so each entry takes a sum over at most $2^{8w}$ choices. The
number of external bits at a group is $16(r-1)w$.

As $m\to\infty$ with $2^m\le t$, our choice of $d_0$ gives
\[
 \log r=\tfrac13\log B-O(\log t),\qquad
 d_0\sim t/(3m),\qquad r^2 b_0\sim B,\qquad rf/b_0=O(1/t).
\]
For the first two relations,~\eqref{eq:depth} loses at most
$2L/3+m+1$ from $t/3$ in $\log r$, and $m\le\log t$. For the
last two, $B/r^2\ge rt^2$ while $f=O(t)$. Hence the ceiling in
\eqref{eq:words} eventually determines $b_0$. Its total rounding
error is less than $r^2=o(B)$. It follows that $w\sim b_0$ and that
the $4rJw$ original bits total $(8+o(1))B$.

There are at most $2^{6(r^2-1)+4rw}$ choices of the boundary states
and last-test packets combined. Here $r^2/U=o(1)$ and
$rw/U\sim\sqrt t/r=o(1)$. For each choice, the arrays of side
digits, the external indices of a group and its two internal packets
all have $o(U)$ bits. Each assignment uses a polynomial number of
operations on integers of $\poly(B)$ bits. The total construction
cost is therefore $2^{o(U)}$.

\section{Two factorisations of a crossing}\label{ap:cross}

In Figure~\ref{fig:grid} we need a choice of cut for \emph{each}
summand of the same four-index array. We construct a polynomial whose
value at one enforces the two equalities. Its coefficients are the
summands. Computing them at opposite ends of the polynomial yields
the two cuts, with complementary bounds on their index lengths.
This is the crossing construction of~\cite[Appendix~B]{claude} with
separate sizes for the two inputs.

\begin{lemma}[Two factorisations]\label{lem:cross}
Let $x,v$ have length $a$ and $y,u$ length $b$. Put $l=1+\max\{a,b\}$.
There are a positive integer $\Delta$ and $O(l^2)$ integer arrays
$A_s$ such that
\begin{equation}\label{eq:cross}
\begin{aligned}
 \Delta [x=v][y=u]&=\sum_s A_s(x,y,u,v),\\
 A_s(x,y,u,v)
 &=\sum_i L_{s,i}(x,y)R_{s,i}(u,v)
   =\sum_h P_{s,h}(x,u)Q_{s,h}(y,v).
\end{aligned}
\end{equation}
All factors are integral. The bit lengths $p_s,q_s$ of the two indices,
using fixed-length codes with invalid entries set to zero, satisfy
\[
 \sqrt{p_s^2+q_s^2}\le\sqrt{2(a^2+b^2)}+O(\sqrt l).
\]
The tables take $2^{O(l)}$ bit operations to generate. Their entries
and $\Delta$ have $\poly(l)$ bits.
\end{lemma}

We prove the lemma in three steps. Integer partitions label the
possible strings. Weighted matchings give the polynomial. Counting the
partitions that can cross each cut then bounds the two index lengths.

\subsection{Integer transitions}

For a partition $\alpha$ write $|\alpha|$ for the sum of its parts,
$m_n(\alpha)$ for the multiplicity of $n$ and
$M(\alpha)=\prod_n m_n(\alpha)!$. Write $p(j)$ for the number of
partitions of $j$, including $p(0)=1$. Take the least $h,k$ such
that $p(h)\ge2^a$ and $p(k)\ge2^b$, respectively. Inject $x,v$ into
partitions $\mu,\nu$ of $h$ and $y,u$ into partitions $\eta,\xi$
of $k$, using the same injection at both ends of a diagonal. For
example, putting the parts in nondecreasing order and taking the first
partitions in lexicographic order fixes such an injection. A zero-bit
string corresponds to the empty partition. A one-bit string uses
the two partitions $(1,1)$ and $(2)$ of $2$.

For $i,n\ge1$ put
\[
  C(i,n)=\binom{n-1}{i-1},\qquad
  B(i,n)=(-1)^{i-1}n\binom{n+i-1}{i-1}.
\]
Define an integer transition from $\alpha$ to $\beta$, indexed by
a list of positive integers, by
\begin{align*}
 D_\varnothing(\beta,\alpha)&=[\alpha=\beta],\\
 D_{(i,\tau)}(\beta,\alpha)&=
    \sum_{n\in\operatorname{supp}\beta}
       C(i,n)D_\tau(\beta\setminus n,\alpha)
   +\sum_{n\in\operatorname{supp}\alpha}
       m_n(\alpha)B(i,n)D_\tau(\beta,\alpha\setminus n).
\end{align*}
A deletion removes one copy. Equivalently, label all the parts of
$\rho,\alpha,\beta$. Sum over perfect matchings with every pair in
different lists. A part $i$ of $\rho$ paired with an input $n$ has
weight $B(i,n)$ and with an output $n$ has weight $C(i,n)$.
An input paired with an output contributes their equality indicator.
Divide the sum of products by $M(\beta)$. To prove the equivalence,
condition on the partner of the first part of $\rho$. For an output
of size $n$, the $m_n(\beta)$ choices cancel the corresponding
factor in the denominator. This gives exactly the displayed recursion.

For $\mu=(a_1,\ldots,a_d)$ sum over lists $\rho=(i_1,\ldots,i_d)$
with $1\le i_j\le a_j$. Put
\[
 d_{\mu\rho}=\prod_{j=1}^d(-1)^{a_j-1}\binom{a_j}{i_j},
 \qquad z_\nu=M(\nu)\prod_{n\ge1} n^{m_n(\nu)}.
\]
Use the two factors
\begin{align*}
 U_\mu(\beta,\alpha;z)&=\sum_\rho d_{\mu\rho}
       (1-z)^{h+|\rho|}D_\rho(\beta,\alpha),\\
 V_\nu(\beta,\alpha)&=\frac{h!}{z_\nu}D_\nu(\beta,\alpha).
\end{align*}
The first is a polynomial of degree at most $2h$ since
$|\rho|\le h$. The quotient $h!/z_\nu$ counts permutations of cycle type $\nu$,
since the cycles can be rotated independently and cycles of equal
size can be permuted.

\subsection{One polynomial at zero and at infinity}

Consider the two series over all partitions
\begin{align}
 F_0(z)&=\sum_\beta z^{|\beta|}U_\mu(\xi,\beta;z)V_\nu(\beta,\eta),
      \label{eq:zero}\\
 F_\infty(z)&=\sum_\gamma z^{2k-|\gamma|}
                   U_\mu(\gamma,\eta;z)V_\nu(\xi,\gamma).
      \label{eq:infty}
\end{align}
At power $s$, the first sum can use only $|\beta|\le s$ and
the second only $|\gamma|\le2(h+k)-s$. Thus each coefficient is a
finite sum. We show that these series are the expansions of the same
polynomial $F$ at zero and at infinity. In particular
$\deg F\le2(h+k)$ by~\eqref{eq:infty}.

For each $\rho$ form four sets $X,V,Y,U$ of labelled parts of
$\rho,\nu,\eta,\xi$, respectively. Use perfect matchings between
different sets with weights
\[
 \begin{array}{c@{\quad}l@{\qquad}c@{\quad}l}
  \toprule
  \text{Pair}&\text{Weight}&\text{Pair}&\text{Weight}\\
  \midrule
  X_i,V_q & B(i,q)(1-z)^{-i-q}& V_q,Y_n & B(q,n)z^{-n-q}\\
  X_i,Y_n & B(i,n)& V_q,U_n & C(q,n)z^{n-q}\\
  X_i,U_n & C(i,n)& Y_m,U_n & [m=n]\\
  \bottomrule
 \end{array}
\]
Multiply the sum of products by
\[
 \frac{h!}{z_\nu M(\xi)}\, d_{\mu\rho}\, z^{h+k}(1-z)^{h+|\rho|}
\]
and sum over $\rho$. This is a polynomial. Indeed the total weight
of $X,V$ covers the powers of $1-z$ in the denominator, and that of
$V,Y$ covers the negative powers of $z$, since $C(q,n)=0$ for $n<q$.

To identify the two expansions use
\begin{align*}
 \frac{B(i,q)}{(1-z)^{i+q}}
 &=\sum_{n\ge1}B(i,n)C(q,n)z^{n-q} &&\text{at zero},\\
 \frac{B(i,q)}{(1-z)^{i+q}}
 &=\sum_{n\ge1}C(i,n)B(q,n)z^{-n-q} &&\text{at infinity}.
\end{align*}
The first identity is the binomial series, since
$B(i,q+j)C(q,q+j)=B(i,q)\binom{i+q+j-1}{j}$.
The second follows by exchanging $i,q$ and replacing $z$ by $1/z$,
using $B(q,i)=(-1)^{i+q}B(i,q)$.

At zero cut between $(V,Y)$ and $(X,U)$. Each crossing pair passes a
positive integer through the cut. For $X,V$ it is the summation index
$n$, and otherwise it is the part size at $Y$ or $U$. These integers
form $\beta$. The two sides give $D_\nu(\beta,\eta)$ and
$D_\rho(\xi,\beta)$. Including $z^{h+k}$ assigns $q$ to each part
$V_q$ and $n$ to each $Y_n$ in the exponent. An internal $V,Y$
pair cancels both contributions. Every part going through the cut
then contributes exactly its transmitted size. This gives $z^{|\beta|}$.

For fixed pairs and transmitted sizes, there are $M(\beta)$ ways
to label the cut. Each gives a pair of labelled matchings for the
two transitions, and gluing the two matchings reverses this operation.
The factor $M(\beta)$ cancels the denominator of the first transition,
leaving $M(\xi)$ as required. This proves~\eqref{eq:zero}.

At infinity cut between $(X,Y)$ and $(V,U)$. Gluing now gives
$D_\rho(\gamma,\eta)$ and $D_\nu(\xi,\gamma)$, with the same cancellation
of $M(\gamma)$. The exponent from pairs incident to $V$ is
$-h$ plus the weight of $U$ paired with $V$, minus the weight
transmitted directly into $V$. Since the weight of $U$ is $k$, this
is $-h+k-|\gamma|$. Adding $h+k$ gives~\eqref{eq:infty}.

\subsection{Evaluation and ranks}

At $z=1$ all the power $h+|\rho|$ of $1-z$ must be used by $X,V$
pairs. Hence every part of $X$ is paired with $V$ and conversely.
The remaining pairs give $[\eta=\xi]$ after division by $M(\xi)$.
For a matched part $a_j=m$ of $\mu$ and $q$ of $\nu$, summation over
$i_j$ gives
\[
 \sum_{i=1}^{m}(-1)^{m-1}\binom mi B(i,q)
    =q\binom{q-1}{m-1}.
\]
This follows by taking the coefficient of degree $m-1$ in
$(1+x)^m(1+x)^{-q-1}$ and multiplying by $(-1)^{m-1}q$.
A nonzero factor requires $q\ge m$. The two total weights are equal,
so each matched pair has equal sizes. The sum over such matchings is
$z_\nu[\mu=\nu]$. We obtain $F(1)=h![x=v][y=u]$.

Take $\Delta=h!$ and $A_s=[z^s]F$ for $0\le s\le2(h+k)$.
Equation~\eqref{eq:zero} gives the column factorisation, with one
product per $\beta$ using coefficient $s-|\beta|$ in $U_\mu$.
Equation~\eqref{eq:infty} gives the row factorisation using
$s+|\gamma|-2k$. Their respective index counts are
\[
  \sum_{j=\max(0,s-2h)}^s p(j),\qquad
  \sum_{j=\max(0,2k-s)}^{2(h+k)-s} p(j).
\]

For example, with $a=b=1$ the nine coefficients for
$(x,y,u,v)=(0,0,0,0)$ are $(2,-8,28,-56,70,-56,28,-8,2)$.
They sum to $2=2!$. Changing the last two bits to ones gives
$(0,-8,32,-48,34,-16,12,-8,2)$, whose sum is zero.

By the Hardy--Ramanujan formula~\cite{hr},
$\log p(j)=A\sqrt j+O(\log(j+2))$ with
$A=\pi\sqrt{2/3}\log_2 e$. For $h>0$, minimality gives
$\log p(h-1)<a$. The lower estimate for $\log p(h-1)$ first
gives $h=O(l^2)$ and hence
$A\sqrt h\le a+O(\log(l+1))$. This also holds for $h=0$.
The same reasoning applies to $k$. Each index count has at most
$2(h+k)+1$ summands. Taking its logarithm and rounding up adds
$O(\log(l+1))$ to the largest logarithm. The two bit lengths are at most
$A\sqrt s+O(\log(l+1))$ and $A\sqrt{2(h+k)-s}+O(\log(l+1))$.
Taking the Euclidean norm gives Lemma~\ref{lem:cross}, even with
$O(\log(l+1))$ in place of $O(\sqrt l)$.

\subsection{Computing the factors}\label{ap:factors}

The sum over lists $\rho$ in $U_\mu$ need not be expanded explicitly.
For a suffix $\sigma$ of $\mu$ and an integer $d$, tabulate
\[
  T_{\sigma,d}(\beta,\alpha)
    =\sum_{|\rho|=d} d_{\sigma\rho}D_\rho(\beta,\alpha).
\]
Here the lists have the same componentwise restrictions as in the
definition of $U_\mu$, now for $\sigma$. Initialise the empty suffix
by $[d=0][\alpha=\beta]$. For $\sigma=(m,\tau)$, sum over
$1\le i\le\min(m,d)$ with weight $(-1)^{m-1}\binom mi$.
Each summand uses the two deletion sums in the recursion for
$D_{(i,\tau)}$, replacing the remaining transition by
$T_{\tau,d-i}$. This gives the table by induction on the suffix
length. Multiplication by $(1-z)^{h+d}$ and summation over $d$
recover $U_\mu$. The same recursion without the degree variable
computes the ordinary transitions in $V_\nu$.

There are $2^{O(l)}$ partitions of weight at most $2(h+k)$.
They can be generated by appending parts in nondecreasing order.
A constant number of partition indices, the suffix position and a
degree at most $h$ therefore give $2^{O(l)}$ states. Each recursion
step has polynomially many choices and factors with $\poly(l)$ bits.
A path has length $O(h+k+1)$, so even the sum of absolute values over
all paths has $\poly(l)$ bits. The factorials and binomial coefficients
obey the same bound. The total construction time is $2^{O(l)}$ bit
operations. This completes the proof of Lemma~\ref{lem:cross}.

\section{The cost of reducing the grid}\label{ap:grid}

The normalisation in~\eqref{eq:size} is chosen so that a bundle of
direct edges and a bundle of crossing indices can be compared on the
same scale. We first charge the two proposed cuts together, then bound
the number and size of the tables constructed along the selected paths.

\subsection{The loss at one split}\label{ap:gridstep}

Use the notation of Section~\ref{sec:split}. Thus $a+b=j$,
$R=K^a$, $S=K^b$ and $N=RS$. Let $j'$ be $a$ or $b$ according to
the chosen cut and let $A'$ denote the resulting size.

\begin{lemma}\label{lem:step}
For every choice of outer coefficients, the selected direction satisfies
\[
 \frac{(A')^2}{j'}\le
 \big(1+O(1/t)\big)\frac{A^2}{j}+O(N^4t^4).
\]
\end{lemma}
\begin{proof}
For diagonals of lengths $l_1,l_2$, let $p,q$ be the two index lengths
at the chosen $s$. If $\max(l_1,l_2)\ge t^2$, the relative error in
Lemma~\ref{lem:cross} is $O(1/t)$. Otherwise both squared lengths
are $O(t^4)$. Hence
\[
 (p^2+q^2)/2\le (1+O(1/t))(l_1^2+l_2^2)+O(t^4).
\]
For two fixed rows the squared new length is at most
\[
 S^2\left(\sum_{\rm direct} b_e^2+\tfrac12\sum_{\rm subarrays}p^2\right),
 \qquad S+2\binom S2=S^2 ,
\]
by weighted Cauchy--Schwarz. The weights are one for a direct
string and two for a new index. These are precisely the numbers of
old edges they represent. The factor $1/2$ on the new indices makes
the joint estimate on $p^2+q^2$ applicable without a constant loss.
Apply the same inequality to columns.
Multiply the two bounds by $R^2/2$ and $S^2/2$ respectively and sum
over pairs. Each direct edge occurs once. The two index lengths of
each subarray now occur together. There are fewer than $N^2$
subarrays, so
\[
  A_R^2+A_S^2\le(1+O(1/t))A^2+O(N^4t^4).
\]
The smaller of $A_R^2/a$ and $A_S^2/b$ is at most
$(A_R^2+A_S^2)/(a+b)$.
\end{proof}

\subsection{Uniform bounds down to the last level}\label{ap:gridtotal}

\begin{proposition}\label{prop:input}
For $K=2^m\le t$ with $m\to\infty$, the entire reduction down to $K$
vertices takes $2^{o(U)}$ bit operations, excluding the evaluations
of the resulting graphs. There are $2^{o(U)}$ such evaluations.
Each graph satisfies the bound~\eqref{eq:budget}.
\end{proposition}
\begin{proof}
At the root, all edges have length $16w$, so
$A_0=8r^2w\sqrt{1-1/r}\sim8B$ by Appendix~\ref{ap:digitcost}.
Since $j'\le2j/3$, a path has length $O(\log t)$. The multiplicative
losses in Lemma~\ref{lem:step} give $1+o(1)$ in total, and the sum of
the additive losses is $O(r^4t^4\log t)=o(U^2)$. Here and below any
fixed power of $t$ is $B^{o(1)}$. Thus at every node
\begin{equation}\label{eq:early}
  A^2/j\le(1+o(1))A_0^2/d_0=(192+o(1))U^2m.
\end{equation}
At $j=1$ this gives~\eqref{eq:budget}.

Each node has $O(N^2)$ indices to choose, each with $\poly(B)$
possibilities by Lemma~\ref{lem:cross} and~\eqref{eq:early}.
A path of $O(\log t)$ levels thus uses $O(r^2t\log t)=o(U)$ bits
to specify its choices. This bounds both the logarithm of the number
of leaves and that of the number of nodes, uniformly in the initial
graph. For a single group of at most $S$ vertices,
the total length of the old edges touching the group is at most
\[
 \sqrt{SN E}=A\sqrt{2/R}
       =O\left(U\sqrt{mj/2^{mj/3}}\right)=o(U).
\]
This holds uniformly since $mj\ge m\to\infty$. At the new vertex
the incident length is at most $A'\sqrt{2/K^{j'}}=o(U)$ by
the same argument. We may enumerate all the old and new strings
needed for one table. Even the cost of constructing the crossings
is $2^{o(U)}$ by Lemma~\ref{lem:cross}. The bit lengths of the entries
are accounted for in Appendix~\ref{ap:cost}.
\end{proof}

\section{Cube conversion and the finite search}\label{ap:transfer}

The conversion in Section~\ref{sec:conversion} has to meet two
requirements. It must keep the sum of squared lengths small, and a
single algorithm must find the necessary identities as the dimension
grows. The metric comparison gives existence at a fixed dimension.
Bounding the search and reusing a finite list gives uniformity.

\subsection{The metric inequality}\label{ap:metric}

For the complete graph $\calD$ and cube $\calS$ on $V$ from
Section~\ref{sec:conversion}, the following estimate is the
iterated quadrilateral inequality~\cite{sato}.

\begin{lemma}\label{lem:metric}
For any placement of $V$ in a $\mathrm{CAT}(0)$ space, writing $d_e$
for the distance between the endpoints of $e$, we have
\begin{equation}\label{eq:metric}
 \sum_{e\in\calD}d_e^2\le
 \frac K2\sum_{e\in\calS}d_e^2.
\end{equation}
\end{lemma}
\begin{proof}
For points $A,C$ with midpoint $M$, the midpoint inequality gives
\[
 2d(B,M)^2\le d(B,A)^2+d(B,C)^2-\tfrac12d(A,C)^2.
\]
Use it also for $D$ and apply the triangle inequality through $M$
to $d(B,D)$. The sum of the two squared diagonals is at most the
sum of the four squared sides. In an $R\times S$ array sum over all
two-by-two subarrays and include direct pairs. Each horizontal pair occurs once as a direct pair and $R-1$
times in subarrays. A vertical pair occurs $S$ times in total.

For the cube, take two rows corresponding to the first bit and
$S=2^{m-1}$ columns for the remaining bits. The vertical edges now
have coefficient $2^{m-1}$. Each row contributes twice its complete
sum of squared distances. By induction on $m$ the edges within that
row have coefficient $2\cdot 2^{m-2}=2^{m-1}$ as well. The base case
$m=1$ is equality. This proves~\eqref{eq:metric}.
\end{proof}

\subsection{Applying the conversion theorem}\label{ap:external}

For an edge set $G$ and bit lengths $b$, let $W_G(b)$ be the tensor with
one index at each vertex containing independent strings for all its
incident edges. Its entry is one if the two strings on every edge
agree, and zero otherwise. Pairing this tensor with the vertex functions
recovers Definition~\ref{def:network}.

\begin{proposition}[External conversion theorem, specialised]\label{prop:EP}
For fixed $m$ and any $\eps>0$ there is an exact identity over $\QQ$
\begin{equation}\label{eq:EP}
 W_{\calD}(b)=\sum_\alpha
    \bigg(\bigotimes_{v\in V} L_{v,\alpha}\bigg) W_{\calS}(c_\alpha),
 \qquad
 2\sum_{e\in\calS}c_{\alpha,e}^2
       \le K(1+\eps)\sum_{e\in\calD} b_e^2+O(1).
\end{equation}
The number of terms is polynomial in $1+\max_e b_e$ for these fixed
parameters. The matrices $L_{v,\alpha}$ go from the new local indices
to the old ones.
\end{proposition}
\begin{proof}
Use the theorem \emph{Conversion of a fixed motif} in~\cite{euclid}
with demand masses one, supply masses $K/2$ and comparison constant
one. The supply graph is connected. By the metric theorem in the same
work the wire pseudometric of each spectral point admits a
$\mathrm{CAT}(0)$ realisation. Hence Lemma~\ref{lem:metric} verifies
the required inequality. In the notation of the conversion
theorem the two squared norms are $\sum_{\calD}b_e^2$ and
$(2/K)\sum_{\calS}c_{\alpha,e}^2$. Take comparison slack $\eps$ and
multiply by $K$ to get~\eqref{eq:EP}. Its polynomial bound on the
number of terms follows from the fixed number of integer indices,
each of size $O(1+\max_e b_e)$.
\end{proof}

\subsection{Finding a finite catalogue}\label{sec:search}

The constants in Proposition~\ref{prop:EP} depend on the dimension.
The following finite search implements the choice of $m$ in
Section~\ref{sec:roadmap}. Set $P=K^2$. For every integer vector
$z\in\{0,\ldots,P\}^{\calD}$ with $\max z_e=P$, search for an integer
step $h\ge1$, an integer scale $s\ge1$ and a list of $M'$ terms giving
\begin{equation}\label{eq:check}
\begin{split}
 s W_{\calD}(hz)&=\sum_{\alpha=1}^{M'}
        \bigg(\bigotimes_v L_{v,\alpha}\bigg) W_{\calS}(c_\alpha),\\
 M'&\le2^h,\qquad
 2\sum_{e\in\calS}c_{\alpha,e}^2\le
        (1+1/m)K h^2\sum_{e\in\calD}z_e^2 .
\end{split}
\end{equation}
All entries must be integers. For fixed $m,z$ take $\eps=1/(2m)$
in Proposition~\ref{prop:EP} and let $h$ grow. The additive constant
is absorbed and the polynomial number of terms is at most $2^h$.
Choose one common denominator $d$ for all entries of all
$L_{v,\alpha}$, multiply each map by $d$ and take $s=d^K$.
There are exactly $K$ local maps in each tensor product, so this
gives the same scale for every term.

Check~\eqref{eq:check} at every independent assignment of strings to
the old edge ends. For each $\alpha$, sum the product of the local
entries over one string per new edge. The sum over $\alpha$ must be
$s$ when all old pairs agree and zero otherwise.

Enumerate positive integer codes up to $t$. After the leading one, each
nonnegative integer is a run of ones followed by zero. Signed entries
use the enumeration $0,-1,1,-2,2,\ldots$. Encode $h,s,M'$ followed by
the new lengths and local matrices in a fixed order for each term.
Every finite certificate has a code. Reject impossible array sizes
before allocating memory. A successful code has $O(\log t)$ bits, so
$h=O(\log t)$. For every $m\ge1$ with $K=2^m\le t$ seek this
catalogue and the single square identity of
Appendix~\ref{ap:rank}. Keep the largest $m$ for which both
searches succeed. If none succeeds, use Appendix~\ref{ap:small}.

There are at most $(P+1)^P$ vectors for one $m$. Every length
checked is polynomial in $t$, and so is the number of edges. Checking
all string assignments in the identities therefore costs
$2^{\poly(t)}=2^{o(U)}$ operations. For fixed $m$ there are only
finitely many required codes. Eventually $t$ exceeds them all.
It follows that the selected $m$ tends to infinity.

\subsection{Applying the same identity many times}\label{ap:padding}

If $b_*=\max_e b_e$ is zero, return the product of the vertex scalars.
Otherwise choose
\[
 z_e=\ceil{P b_e/b_*},\qquad N_0=\ceil{b_*/(hP)}.
\]
Pad each old string to length $\widetilde b_e=N_0 h z_e$, requiring
zero padding at both ends. Use $N_0$ copies of~\eqref{eq:check}.
For every choice of one term per copy concatenate the new fields on
each edge. At each vertex sum the old function against the product
of the corresponding local matrices. More explicitly, write $x_j$
and $y_j$ for the old and new indices of copy $j$ at vertex $v$.
Let $\widetilde A_v$ be zero unless all padding bits are zero, and
otherwise equal to the old entry. The new table is
\begin{equation}\label{eq:tablemap}
 B_v(y_1,\ldots,y_{N_0})=
 \sum_{x_1,\ldots,x_{N_0}}\widetilde A_v(x_1,\ldots,x_{N_0})
       \prod_{j=1}^{N_0} L_{v,\alpha_j}(x_j,y_j).
\end{equation}
Expanding the network sum~\eqref{eq:network} and summing over the
$\alpha_j$ applies~\eqref{eq:check} once per copy. The result is
$s^{N_0}$ times the old value. In particular the final division is
exact even when an individual summand has negative entries.

From $z_e\le P b_e/b_*+1$, $z_e\le P$ and
$N_0\le b_*/(hP)+1$ we get
$0\le\widetilde b_e-b_e\le b_*/P+hP$. Padding therefore increases
the Euclidean norm by at most
\[
 \norm{\widetilde b}_2-\norm b_2
 \le\sqrt{|\calD|}\,(b_*/P+hP)
 \le O(1/K)\norm b_2+O(hK^3).
\]
Since $hN_0\le b_*/P+h=o(U)$ by~\eqref{eq:budget}, the number of
choices is $2^{o(U)}$. For the resulting lengths $c$, the triangle
inequality for the Euclidean norm in~\eqref{eq:check} gives
\[
 \frac K{2U^2}\sum_{e\in\calS}c_e^2
 \le (1+1/m)\frac{K^2}{4U^2}\norm{\widetilde b}_2^2
 \le (96+o(1))m .
\]
Indeed $K\le t$, $h=O(\log t)$ and $hK^4=o(U)$, so the additive
padding term vanishes after normalisation. This proves~\eqref{eq:after}.
The old and new incident lengths at each vertex are $O(U\sqrt{m/K})$ and $O(Um/\sqrt K)$ by
Cauchy--Schwarz, since each new vertex has $m$ neighbours.
Writing the new tables takes $2^{o(U)}$ operations.

\section{Square products and the last nine axes}\label{ap:order}

The cost calculation separates the algebra from the order of
contractions. A finite square identity bounds the cost at a given
width. Orthogonality on the Boolean cube then gives an order for
which that width is small throughout.

\subsection{Checking and reusing a fixed square identity}\label{ap:rank}

For each $m$ the search of Appendix~\ref{sec:search} asks for a single
identity with a positive integer step $h'$ and rank $D$. It must
multiply squares of side $2^{h'}$ using $D$ products of linear forms,
with
\begin{equation}\label{eq:rank}
 2^{2h'}\le D,\qquad D^{4m}\le 2^{h'(9m+4)} .
\end{equation}
Specifically, encode $h'$, a positive integer scale, $D$, and three
integer coefficient arrays for each product. The arrays give a linear
form in each input and the contribution of the product to each output
entry. Check that summing these contributions gives the scale times
the correct answer for each pair of matrix units. Bilinearity proves
the identity for arbitrary inputs.

Let $M_2$ be the multiplication tensor for two-by-two matrices.
The external upper bound on the exponent~\cite{square,uz} gives
\[
  \lim_{h\to\infty}\frac{\log\operatorname{rank}_{\QQ}
       (M_2^{\otimes h})}{h}\le\frac94 .
\]
The bound over $\QQ$ follows by invariance of asymptotic rank under
field extensions~\cite[Theorem~3.10]{spectrum}, as in~\cite{uz}.
Regrouping the $h$ binary row, column and summation indices
identifies this tensor power with multiplication of side $2^h$.
For fixed $m$ some $h'$ therefore admits a rational decomposition
with $D\le 2^{(9/4+1/m)h'}$. Clear denominators in each of the
three coefficient arrays by one common multiple per family, taking
their product as the scale. Append zero products if necessary to
reach $2^{2h'}$. Raising the upper bound to the power $4m$ gives
the integer test in~\eqref{eq:rank}.

The identity also applies to matrices of blocks. Every term is an
ordered product with the left block first, and the basis test gives
the correct coefficient of every such product. No commutation of
blocks is needed.
For a square of side $2^w$, use $\floor{w/h'}$ levels of this block
recursively and ordinary multiplication for the remaining size.
The logarithm of the number of scalar products is at most
\begin{equation}\label{eq:blocks}
 \floor{w/h'}\log D + 3(w\bmod h')
       \le (9/4+1/m)w+3h' .
\end{equation}

The linear operations cost at most a polynomial factor more.
At level $i$ there are $D^i$ subproblems and each has
$2^{2(w-ih')}$ entries per matrix. Their total number of entries
cannot decrease with $i$ by~\eqref{eq:rank} and is bounded by the final number of scalar
products. The work per entry per level is polynomial in the block
description size. If $W$ bounds the chosen $w$ and $m\ge2$, the two
tables in the final inner product are outputs of the preceding step,
so they have at most $2^{2W}$ entries each.

\subsection{Averages on subcubes}\label{ap:average}

Write $c_i(z)$ for the length of the edge in direction $i$ incident
to $z\in\{0,1\}^m$. It is independent of $z_i$. In view of
\eqref{eq:after}, we can take $Y=(4\sqrt6+o(1))U$ such that
\[
 f_i(z)=\frac{2^{m-1}}{Y}c_i(z),\qquad e_i=\EE f_i^2,\qquad
 \sum_i e_i=\frac{K}{2Y^2}\sum_{e\in\calS}c_e^2\le m .
\]
All expectations use uniform independent bits. We use the usual
inner product $\langle g,h\rangle=\EE[gh]$ on the Boolean
cube~\cite[Chapter~1]{odonnell}. In this argument we
measure lengths in units of $Y$. When $j$ axes remain, the length in
direction $i$ at a vertex is
\begin{equation}\label{eq:conditional}
  2^{1-j}\EE[f_i\mid\text{values of the other $j-1$ remaining bits}] .
\end{equation}
Indeed this is the sum of the $2^{m-j}$ original lengths with those
bits fixed, divided by $Y$.

\subsection{A common choice of nine coordinates}\label{ap:nine}

\begin{lemma}\label{lem:reserve}
There are nine axes $H$ such that $e_i\le1+o(1)$ for $i\in H$ and
\[
 \EE[f_i\mid z_{H\setminus\{i\}}]\le1+o(1)
\]
for every assignment of the other eight bits.
\end{lemma}
\begin{proof}
Let $q=\floor{\sqrt m/81}$. Label the $81q$ smallest $e_i$ in nine
rows of $9q$ columns, starting at zero. Each is at most
$m/(m-81q+1)=1+o(1)$. For $0\le a,b<q$ take the nine positions
\[
     (u,a+ub),\qquad 0\le u<9 .
\]
Every column index is at most $9q-9$. Two different choices meet
in at most one position, since equality at two values of $u$ would
force the two affine functions to be identical.

For a fixed axis $i$ in the array, the choices containing $i$ therefore
use disjoint sets of eight other bits. In each such choice take an
assignment maximising the absolute deviation from $\EE f_i$, and let $E$
be the event of that assignment. The centred indicators $[E]-2^{-8}$
are pairwise orthogonal by independence. Their squared norms are at
most $2^{-8}$. Their inner products with $f_i$ equal
$2^{-8}(\EE[f_i\mid E]-\EE f_i)$. Bessel's inequality gives
\[
 \sum_{E} 2^{-8}\big(\EE[f_i\mid E]-\EE f_i\big)^2\le e_i .
\]
For a candidate set, sum the nine squared maximum deviations.
The sum of these quantities over all candidates is at most
$2^8\sum_{i\text{ in the array}} e_i=O(q)$. Among $q^2$ candidates
one therefore has every deviation $O(q^{-1/2})$. The result follows since
$\EE f_i\le\sqrt{e_i}$.
\end{proof}

\begin{proof}[Proof of Proposition~\ref{prop:order}]
Keep $H$ to the end. Remove the other axes in decreasing order of
$e_i$. At any stage with $j\ge10$ axes left, their total $e_i$ is
at most $(1+o(1))j$. Indeed the average outside $H$ starts at most
$m/(m-9)$ and cannot increase. By Cauchy--Schwarz on the event in
\eqref{eq:conditional}, a single edge has length at most
$\sqrt{2^{1-j}e_i}$. Summing at a vertex and applying
Cauchy--Schwarz again gives
\[
  (1+o(1))\,j\,2^{(1-j)/2}<1/2
\]
for large $m$. The expression decreases with $j\ge10$.
This bounds each of the three lengths in the product.

Now eliminate the nine reserved axes in any order. Lemma~\ref{lem:reserve}
continues to hold when fewer bits are fixed, by averaging. With
$2\le j\le9$ each edge has length at most $2^{1-j}(1+o(1))$.
The shared index consists of one edge, and each other index consists
of $j-1$ edges. Thus the largest length is at most
\[
  (1+o(1))(j-1)2^{1-j}\le 1/2+o(1).
\]
The remaining two groups give the final inner product.
Multiplying by $Y$ proves the claim.
\end{proof}

\section{Bit costs and proof of the main theorem}\label{ap:cost}

To justify~\eqref{eq:combine} we must control the size of intermediate
integers. A convenient quantity is the sum, over vertices, of the
largest entry lengths in their tables.

\begin{proof}[Proof of Theorem~\ref{res:main}]
The bijection in Appendix~\ref{ap:geometry}, the local counts and
Lemma~\ref{lem:consecutive} give the required count before the graph
transformations. Identities~\eqref{eq:cross}, \eqref{eq:check}
and~\eqref{eq:product} preserve it. For the other inputs correctness
follows from Appendix~\ref{ap:small}.

\role{Search and addressing}
Each code in Appendix~\ref{sec:search} has at most $\ell(t)$ bits.
Reject oversized arrays before allocation by comparing each
dimension exponent with the bit length of the remaining code size.
Counters for string tuples and addresses in dense arrays use the
total field length, plus a polynomial number of bits for table
identifiers. The field lengths are $\poly(t)$ in the search and
$\poly(B)$ in the network by Appendices~\ref{ap:digits}--\ref{ap:order}.

\role{Growth of table entries}
Bound entries at $v$ by $2^{L_v}$ in absolute value. A product
adds exponents, and a sum of at most $2^q$ terms adds $q$ to
their maximum.
Initially each term counts at most $H^{2r^2}$ translations, and
there are at most $H^{4r^2}$ side choices. Thus $\sum_v L_v$
is polynomial in $B$.

At one split, let $G$ be a selected group, $q_G$ a bound on the
number of bits being summed out, and $d_G$ the sum of the bit
bounds of its local factors. The new table admits the bound
\[
 L'_G=\sum_{v\in G} L_v+q_G+d_G .
\]
Each old vertex occurs in just one $G$. The sum of the $q_G$ is
polynomial in $B$ by Appendix~\ref{ap:gridtotal}. The same holds for
the $d_G$ since there are $O(N^2)$ boxes and each factor has
$\poly(B)$ bits by Appendix~\ref{ap:factors}. Consequently
$\sum_G L'_G$ increases by at most $\poly(B)$ at each of
$O(\log t)$ levels. In~\eqref{eq:tablemap} there is one old vertex
per new vertex and a polynomial number of maps of bounded description
size, so this estimate applies there as well.

\role{Products and division}
At one block level, a linear form with $a$ terms and coefficients
below $2^b$ in absolute value adds at most $b+\ceil{\log a}$ bits.
The code bounds the sizes of all three coefficient arrays. A path
through one matrix product has at most $w$ block levels, with one
scalar multiplication at a leaf. That multiplication adds the size
bounds of its inputs. Consequently each merge adds at most $\poly(B)$
to the sum of the bounds of its two tables. There are at most $K-1$
merges in a cube. All
normalising scales have polynomial bit length, including their products
over a level. At each division the numerator is a multiple of the
scale by the corresponding identity over the integers. Finally, any
sum over the outer choices adds at most their logarithmic count to
the size bound. All intermediate integers therefore have $\poly(B)$
bits, including those before exact divisions. School arithmetic on these integers, index permutations and
random access therefore cost at most $\poly(B)$ per operation.
The local transition construction in Appendix~\ref{ap:factors}
additionally uses $2^{O(l)}$ operations for a crossing of width
parameter $l$. The bound $l=o(U)$ is uniform by~\eqref{eq:early},
since $\max_e b_e\le\sqrt{2}A/N$. Thus the local overhead remains
$2^{o(U)}$.

\role{Total cost}
Appendix~\ref{sec:search} gives $m\to\infty$, and $m\le\log t$
implies $d_0\to\infty$. Only finitely many inputs use
Appendix~\ref{ap:small}. Proposition~\ref{prop:input} and
Appendix~\ref{ap:padding} bound both the number of cube evaluations
and their preparation cost by $2^{o(U)}$. Trying the $m!$ orders
also costs $2^{o(U)}$. Each cube uses $K-1\le t$ contractions and
$h'=O(\log t)=o(U)$. Applying~\eqref{eq:blocks} and
Proposition~\ref{prop:order} gives~\eqref{eq:combine} and hence
\eqref{eq:time}. Every bit of working memory is charged when written,
so the same bound holds for space.
\end{proof}

\section{The arithmetic branch}\label{ap:small}

For any input on which the bounded search yields no usable dimension,
we still need an exact answer. Fixing a primitive direction makes
the two side lengths independent integer multiples. The resulting
weighted floor sums can be grouped by their common quotients, following
the arithmetic approach of~\cite{mfcs,r1,r3}.

\role{Separating directions}
The axis-parallel contribution is $\binom n2^2$. For a tilted
rectangle write $a=pg$, $b=qg$ with $\gcd(p,q)=1$. Then $ac=bd$
is equivalent to $c=qk$, $d=pk$ for a unique positive $k$.
Remove the coprimality condition by M\"obius inversion~\cite{dlmf}. For $m\ge1$
let $(C,S,P)(m)$ be the sum of $(1,X+Y,XY)$ over positive $p,q,g,k$
with $X=pg+qk$, $Y=pk+qg$ and $\max(X,Y)\le m$. We obtain
\[
  F(n)=\binom n2^2+
  \sum_{1\le e\le(n-1)/2}\mu(e)
       \big(n^2 C(m)-ne S(m)+e^2P(m)\big),\qquad
       m=\floor{(n-1)/e}.
\]
Indeed, the sum of $\mu(e)$ over the common divisors of $p,q$
is $[\gcd(p,q)=1]$. Taking $e$ out of both variables leaves
$(n-eX)(n-eY)$ translations. The three terms of this product
give the three sums. For an interval of $e$ on which $m$ is constant,
accumulate $\mu(e)$, $e\mu(e)$ and $e^2\mu(e)$ and evaluate the
triple just once.

\role{Reducing to a staircase}
Swapping the entries of either pair interchanges $X,Y$, which
leaves the three summands invariant. Exchanging the whole pairs
preserves both spans. Sort within each pair, then order the pairs
by their larger elements. The domain becomes $p\ge q$, $g\ge k$, $p\le g$, with weight
$(2-[p=q])(2-[g=k])(2-[p=g])$. For $p=g$ both orders of the
smaller elements are already present, so the final factor is one
even when $q\ne k$. Now $X-Y=(p-q)(g-k)\ge0$ and $p^2\le pg\le m$.
Requiring the upper endpoint for $g$ to be at least both $k$ and $p$
gives
\[
 1\le k\le h=\min\{\floor{m/(p+q)},\floor{(m-p^2)/q}\},
 \qquad
 \max(p,k)\le g\le\floor{(m-qk)/p}.
\]
For fixed $p,q$ the two nonconstant summands have the form
\[
 X+Y=(p+q)(g+k),\qquad
 XY=pq(g^2+k^2)+(p^2+q^2)gk.
\]
Summing over $g$ raises the total degree by at most one. The lower
endpoint and the equality corrections give polynomial sums on
$k\le p$ and $k>p$. At the upper endpoint it suffices to
evaluate
$\sum_{0\le i<h} i^j y_i^l$ for $j+l\le3$, $l\ge1$, where
$y_i=\floor{(Ai+D)/M}$ initially has $A=-q$, $D=m-q$, $M=p$.

\role{Reciprocity}
Remove the integral affine part by Euclidean division of $A,D$ by
$M$ and expand. For $0\le A,D<M$, a zero maximum gives zero moments.
Otherwise $A>0$ and for $1\le v\le y_{h-1}$ we have
$y_i\ge v$ precisely when $i\ge h_v=\floor{(Mv-D+A-1)/A}$.
Hence
\[
  \sum_{i<h} i^j y_i^l=
  \sum_{v=1}^{y_{h-1}}\big(v^l-(v-1)^l\big)
       \left(\sum_{i<h}i^j-\sum_{i<h_v}i^j\right).
\]
The right side has degree at most $j+l$ in $v-1,h_v$ and denominator
$A<M$ in the floor. This is the same moment problem with the next
Euclidean denominator. One can store the removed affine parts on a stack and unwind it
when the maximum becomes zero. A segmented sieve supplies $\mu(e)$
in order. All reciprocal calls terminate since the positive
denominators strictly decrease. This proves correctness for every
$n$, including $n=1$, when the tilted sum is empty.

\section{Formalisation and numerical checks}\label{ap:checks}

We proved in Lean that the algorithm returns $F(n)$ for every $n\ge1$,
whether the search for identities succeeds or fails. The proof
of~\eqref{eq:time} in the cost model of Appendix~\ref{ap:cost} uses
three additional hypotheses. The Hardy--Ramanujan estimate~\cite{hr} bounds the number of partitions
at each crossing. The fixed-motif conversion theorem~\cite{euclid}
and the rational matrix rank bound~\cite{square,uz} guarantee the
existence of the required identities for each fixed cube dimension.

The arXiv ancillary files include the Lean~4.36.0 proofs, dependency
versions and build instructions. We rechecked 34 proofs and their
dependencies. With both the default block size and
a block size of seven, the arithmetic algorithm gave
$F(1024)=1\,275\,797\,150\,128$.

\section{AI methodology}\label{ap:ai}
We used OpenAI Codex to explore digit encodings, compare contraction
orders, derive bounds on index lengths and develop proofs. It also
helped with the literature review, writing, figures and typesetting.
Codex generated Lean proofs and code for numerical checks.

\end{document}